\documentclass{iopjournal}
\usepackage{amsmath}
\usepackage{cite}

\begin{document}

\articletype{Article type} 

\title{Thermomechanical Analysis of Phase Change Material Based Photonic Structures}

\author{Tinsae Geremew Behaga$^{1,*}$\orcid{0000-0000-0000-0000}, Muzhang Huang$^1$\orcid{0000-0000-0000-0000}, Juejun Hu$^{2}$\orcid{0000-0000-0000-0000} and Hyun Jung Kim$^1$\orcid{0000-0000-0000-0000}}

\affil{$^1$Department of Aerospace Engineering, Korea Advanced Institute of Science and Technology, Daejeon 34141, South Korea}

\affil{$^2$Department of Materials Science and Engineering, Massachusetts Institute of Technology, Cambridge, MA 02139, USA}

\affil{$^*$Author to whom any correspondence should be addressed.}

\email{tinsaegbehaga@kaist.ac.kr}


\begin{abstract}
Phase change materials (PCMs) have emerged as an important platform for active photonic devices due to their large and reversible optical contrast, nonvolatility, and compatibility with integrated photonics. During repeated switching, however, phase transformation and localized thermal cycling generate significant thermomechanical loading within PCM photonic structures, which can strongly influence structural integrity and device performance. In this work, we developed a multiphysics thermomechanical framework using a finite element model to simulate the coupled electrothermal, phase transition, and mechanical behavior of a multilayer GSST based photonic device. Crystallization induced volume shrinkage and thermal expansion mismatch are incorporated to capture the dominant sources of stress generation during switching. Four representative geometries, namely patch, grating, fishnet, and pillar structures, are analyzed to evaluate the influence of geometric patterning on interface traction. The results show that the four geometries undergo comparable temperature evolution and exhibit similar representative normal and shear traction levels, within the numerical uncertainty of the analysis, with no systematic dependence on geometric segmentation. The improved endurance of patterned structures reported experimentally may therefore be related to anchoring regions that interrupt the delamination path, where the cladding bonds directly to the heater, rather than to a reduction in the traction acting at the PCM–heater interface. Additional analyses performed for the patch geometry show that residual stress in the PCM strongly alters the representative normal traction, whereas pre-stress in the SiN$_x$ cladding produces a more moderate change, highlighting the importance of fabrication induced stress in the thermomechanical response of PCM photonic structures.

\end{abstract}

\section{Introduction}
Chalcogenide phase change materials (PCMs) are a class of functional materials that can be reversibly switched between amorphous and crystalline states through optical, electrical, or thermal excitation. Their technological importance arises from the large contrast in optical constants, electrical resistivity, thermal conductivity, and mechanical properties between the two phases, together with fast switching kinetics, nonvolatility, and compatibility with on-chip integration \cite{xu2026changing,huang2025pcm,prabhathan_roadmap_pcm,wuttig2017phase,abdollahramezani2020tunable,zhou2022photonic,wang2021advances}. Among the most widely studied PCMs are Ge–Sb–Te alloys, especially Ge$_2$Sb$_2$Te$_5$ (GST), which has long served as a benchmark material because of its large optical and electrical contrast. More recently, compositions such as Ge--Sb--Se--Te (GSST), Sb$_2$S$_3$, and Sb$_2$Se$_3$ have attracted increasing attention for photonic applications because they can reduce optical absorption while maintaining strong nonvolatile optical modulation\cite{zhang_broadband_pcm,zhang2017broadband,dong2019wide,delaney2020new,lawson2024sb2se3}.

These properties have made PCMs an especially powerful active material platform for integrated optics and photonics\cite{fang2022nonvolatile,chen2023nonvolatile}. Unlike conventional volatile tuning mechanisms, PCM switching enables optical states to be programmed and retained without static power consumption. This capability has motivated extensive development of PCM based photonic switches, optical memories, variable attenuators, tunable resonators, phase shifters, metasurfaces, and programmable photonic integrated circuits across visible, near-infrared, and mid-infrared wavelengths\cite{rios2015integrated,zheng2020nonvolatile,zhang2019nonvolatile,rios2022ultracompact,moitra2023programmable,abdollahramezani2022electrically,he2022midinfrared,delaney2021nonvolatile}. The combination of large refractive-index contrast, nonvolatile operation, and compatibility with planar photonic processing makes PCMs attractive for compact and energy-efficient reconfigurable optical systems.

The physical basis of PCM operation is the structural transformation between a disordered amorphous phase and a more ordered crystalline phase. This transformation is accompanied by substantial changes in density and volume, with the crystalline phase typically denser than the amorphous phase, so crystallization is associated with volume shrinkage \cite{njoroge2002density,nazeer2015young,pedersen2001mechanical}. In practical photonic devices, this transformation strain does not occur in a free-standing film but within a mechanically constrained multilayer stack, where the PCM is surrounded by heaters, capping layers, electrodes, claddings, and substrates \cite{guo2008crystallization}. As a result, phase-transition-induced eigenstrain combines with thermal expansion mismatch to generate substantial thermomechanical stress during switching \cite{huang2025pcm,kim2019cycling,popescu2025failure}.

Such thermomechanical loading during repeated switching remains an important challenge in PCM-based devices. In electronic phase-change memory, where electric current passes directly through the PCM and induces phase transition through Joule heating, degradation mechanisms such as void formation, elemental segregation, interfacial degradation, resistance drift, and thermally driven structural damage have been studied extensively \cite{kim2019cycling}. In photonic PCM devices, resistive heaters are often used instead of direct current injection through the PCM to enable uniform large-volume switching. Recent studies have shown that these device architectures can exhibit failure mechanisms distinct from those of their electronic counterparts\cite{martinmonier2022endurance}. In particular, interface delamination has been identified as a major failure mode in PCM photonic devices\cite{popescu2025failure}, which is directly associated with thermomechanical loading.

Given the experimentally identified failure mode, the most mechanically relevant quantities are those that directly describe the load transmitted across the interfaces between the PCM and surrounding materials. In particular, the normal component of interface traction captures opening-mode loading that can drive interfacial separation, while the tangential components capture sliding-mode loading that contributes to mixed-mode delamination. These mode-resolved interface tractions therefore provide an important design consideration for PCM reliability, especially near geometric discontinuities, film edges, and patterned features where interfacial stress concentrations are expected. This interface-centered view differs from many thermomechanical analyses of electronic PCM devices, where hydrostatic stress or von Mises stress has often been reported to assess void formation, volumetric confinement, or shear-dominated deformation within confined memory cells\cite{park2008thermomechanical,miao2025interfacial}. Although such quantities remain useful for interpreting bulk PCM damage, they are not used as the primary metrics in our study because they do not directly resolve the opening and sliding loads that govern interfacial fracture. Accordingly, our analysis focuses on normal and shear interface traction as geometry-dependent indicators of delamination susceptibility, while hydrostatic stress distributions are discussed in the Supplementary Material as complementary bulk stress metrics.

This work establishes a computational thermomechanical framework for evaluating mode-resolved interface tractions in electrothermally switched optical PCM devices. The framework couples electrical Joule heating, transient heat transport, phase-transition-induced volumetric strain, thermal expansion mismatch, and mechanical constraint in a multilayer photonic stack, and uses the resulting stress field to extract normal and shear tractions at the multilayer interfaces. We apply this framework to compare representative PCM geometries, including patch, grating, fishnet, and pillar configurations. This comparison is motivated by prior experimental observations that PCM endurance can depend strongly on geometry: fishnet-type metasurface geometries have shown improved cycling endurance compared with blanket thin films\cite{popescu2024electrically,popescu2025failure}, while nanopatterned PCM islands integrated on photonic waveguides have enabled reversible electrothermal switching beyond $10^{7}$ cycles\cite{dutta2026increased}. These results suggest that geometry can alter not only optical functionality and thermal confinement, but also the mechanical pathway for delamination. The goal of the present study is therefore to test whether computationally predicted interface tractions can provide a mechanics-based indicator for comparing the relative delamination susceptibility, and by extension the relative endurance, of different optical PCM geometries. Rather than attempting to predict an absolute cycle lifetime, the analysis seeks to determine whether geometries known or expected to exhibit improved endurance also show reduced opening- or sliding-mode interfacial loading under otherwise comparable switching conditions.

\section{Numerical Methodology}

\subsection{Device geometry and simulation configuration}

\begin{figure}
 \centering
        \includegraphics[width=0.7\textwidth]{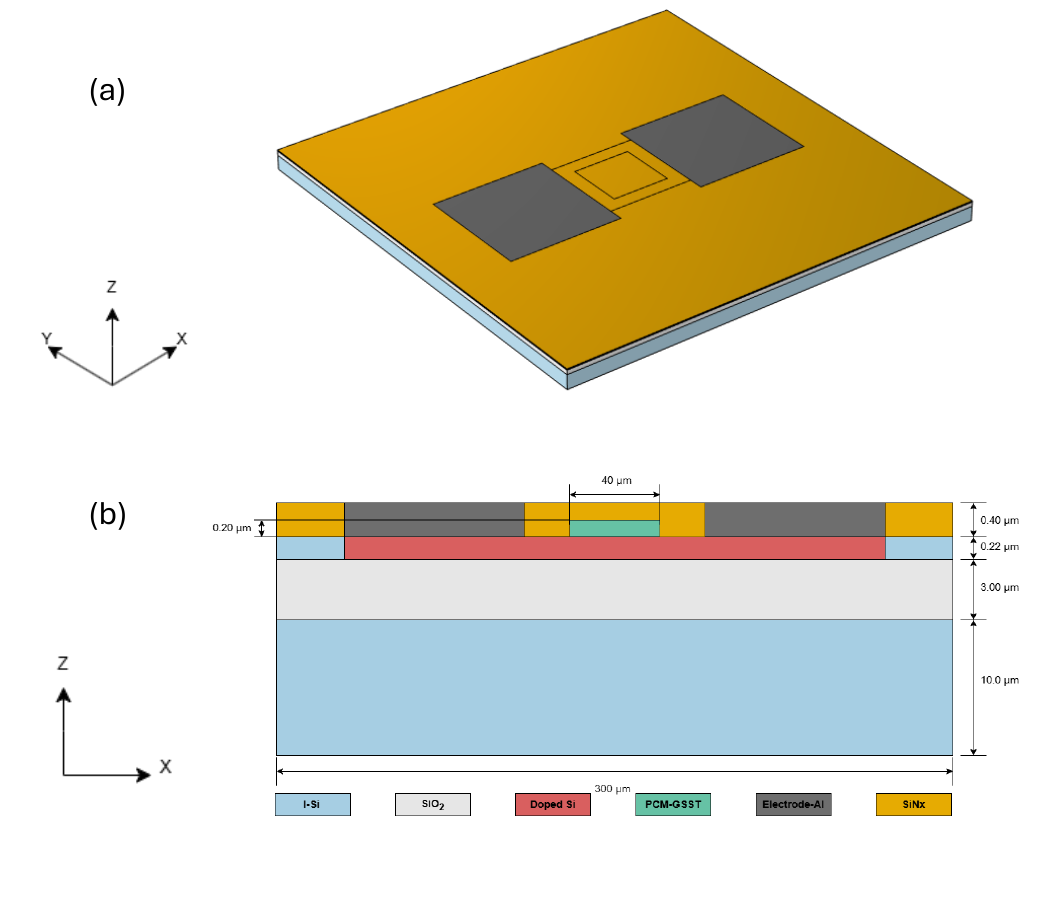}
 \caption{ Device geometry used in the finite element simulations. 
    (a) Three dimensional view of the PCM integrated silicon photonic structure. 
    (b) Cross sectional schematic through the center of the GSST region, showing the intrinsic silicon substrate, buried SiO$_2$ layer, doped-Si heater, GSST phase change region, Al electrodes, and SiN$_x$ cladding.}
\label{fig:device_geometry}
\end{figure}

The finite element model is based on a PCM integrated silicon microheater structure, as shown in Figure~\ref{fig:device_geometry}. The device consists of an intrinsic silicon substrate, a buried SiO$_2$ layer, a doped-Si heater region, a GSST phase change layer, Al electrodes, and a SiN$_x$ upper cladding layer. The intrinsic silicon substrate provides mechanical support and acts as a thermal sink, while the buried SiO$_2$ layer provides electrical isolation between the active region and the substrate. The n-type doped-Si region with a doping concentration of  $10^{20} \text{ cm}^{-3}$ forms the resistive heater, where the applied electrical bias generates localized Joule heating near the GSST region.The SiN$_x$ cladding mechanically confines the GSST during crystallization and reamorphization and also protects from direct exposure to the surrounding environment.The modeled stack consists of a $10~\mu\mathrm{m}$ Si substrate, a $3~\mu\mathrm{m}$ buried $\mathrm{SiO_2}$ layer, a $0.22~\mu\mathrm{m}$ doped-Si heater, a $0.20~\mu\mathrm{m}$ GSST layer, and a $0.40~\mu\mathrm{m}$ $\mathrm{SiN}_x$ cladding, with a lateral domain width of $300~\mu\mathrm{m}$ (Figure~1(b).

The three dimensional geometry in Figure~\ref{fig:device_geometry}(a) represents the computational domain used for the coupled electrothermal and thermomechanical simulations. 
To reduce computational cost, only half of the symmetric device structure is modeled, with symmetry boundary conditions applied at the central symmetry plane. 
The cross sectional schematic in Figure~\ref{fig:device_geometry}(b) illustrates the material stack and the relative placement of the active GSST region, doped-Si heater, Al electrodes, and SiN$_x$ cladding. Because the active GSST, doped-Si, and metal layers are much thinner than the substrate and buried oxide, the vertical dimensions in the schematic are exaggerated for clarity.

\begin{figure}
 \centering
        \includegraphics[width=0.8\textwidth]{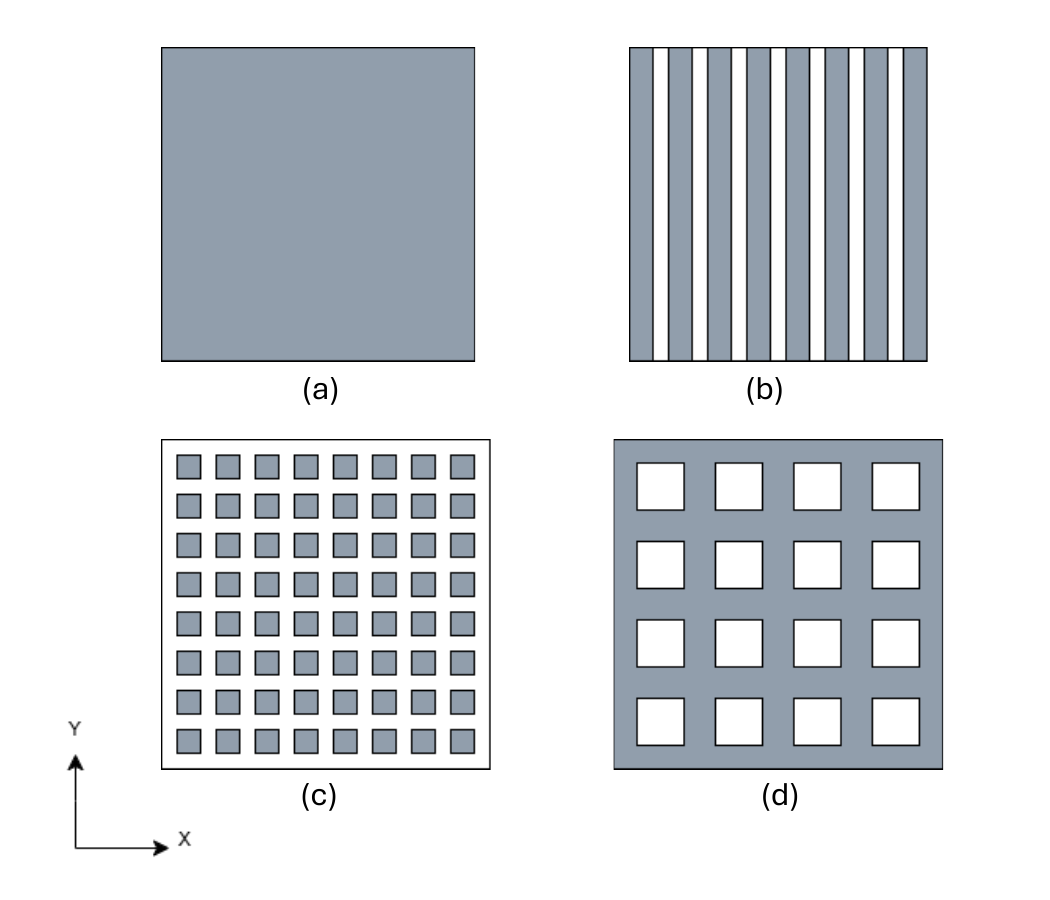}
\caption{Top-view schematic of the four PCM geometries considered in this study: (a) Patch, (b) Grating, (c) Pillar, and (d) Fishnet. The darker regions represent the patterned GSST active material, while the lighter background corresponds to the surrounding layer. Dimensions are given in Supplementary Figure S1}
\label{fig:simul_struct}
\end{figure}

The same base material stack is used for the different PCM geometries considered in this work, including patch, grating, pillar array, and fishnet configurations as shown in Figure~\ref{fig:simul_struct}. 
For these layouts, the surrounding silicon, oxide, cladding, and electrode regions are kept fixed, while only the GSST geometry is modified following configurations used in prior experimental reports\cite{popescu2025failure}.

All configurations share the same material system, electrical excitation, and boundary conditions. The applied voltage pulse, thermal, electrical and mechanical properties, and mechanical constraints are kept identical across all cases. This ensures that any variation in temperature distribution, phase evolution, and stress generation can be directly attributed to differences in geometry rather than changes in material parameters or operating conditions.

These geometric variations significantly affect structural confinement, and geometric discontinuities can intensify thermomechanical loading, particularly near edges and interfaces where stress concentrations are likely to occur \cite{zheng2025confined}. As a result, the selected configurations provide a representative set of structures for analyzing how geometry influences thermomechanical response during phase switching. Prior experimental studies have also reported substantial geometry-dependent differences in endurance, with fishnet and grating structures exhibiting significantly improved cycling stability compared with continuous patch geometries \cite{popescu2025failure}. These observations suggest that geometry may alter not only optical and thermal behavior, but also the interfacial mechanical loading associated with delamination. The present study therefore seeks to examine whether differences in thermomechanical loading, particularly mode-resolved interface traction, can account for the experimentally observed endurance variations among different PCM geometries.

\subsection{Physical problem, boundary conditions, and simulation workflow}
\label{sec:physical_problem_workflow}

The physical problem is formulated as a sequentially coupled electrothermal and thermomechanical analysis. 
A voltage pulse is applied across the Al electrodes to drive current through the doped-Si heater region and generate localized Joule heating near the GSST layer. The resulting transient temperature field controls the phase evolution of GSST and is subsequently used as an input to the mechanical analysis. In the mechanical model, stress is generated by thermal expansion mismatch among the different materials and by the phase change induced strain associated with GSST transformation.

The simulation is performed in two main steps. First, a transient electrothermal analysis is carried out to calculate the  time dependent temperature distribution and phase state. The same voltage pulse sequence is applied to all device geometries so that differences in temperature evolution and phase transformation arise from the PCM layout rather than from the electrical excitation. Second, the calculated temperature field and GSST phase state are transferred to the mechanical model to evaluate the resulting stress field, and interfacial traction. The governing equations for the electrothermal, phase change, and thermomechanical models are described in Sections~\ref{sec:electrothermal_model}--\ref{sec:thermomechanical_model}.

The boundary and load conditions used in the coupled simulations are summarized in Table~\ref{tab:boundary_conditions}. For the electrical problem, the voltage pulse is applied to one Al electrode, while the opposite Al electrode is grounded. All other external surfaces are treated as electrically insulating. For the thermal problem, Joule heating calculated from the electrical solution is used as the heat source. 
The initial temperature of the device is set to room temperature. 
The bottom surface of the Si substrate is fixed at room temperature to represent heat dissipation into the underlying wafer, while the remaining external surfaces are treated as thermally insulating. Convective heat transfer from the exposed surfaces is neglected because heat dissipation is dominated by conduction through the solid device stack under the simulated conditions.

\begin{table}[t]
\centering
\caption{Boundary and load conditions used in the coupled electrothermal and thermomechanical simulations.}
\label{tab:boundary_conditions}
\begin{tabular}{lll}
\hline
Physics & Condition & Implementation \\
\hline
Electrical & Voltage load & Voltage pulse applied to one Al electrode \\
Electrical & Ground & Opposite Al electrode set to 0 V \\
Electrical & Insulation & Remaining external surfaces electrically insulated \\
Thermal & Heat source & Joule heating from electrical solution \\
Thermal & Initial temperature & Room temperature (293.15 K)\\
Thermal & Heat sink & Bottom Si surface fixed at room temperature \\
Thermal & Insulation & Remaining external surfaces thermally insulated \\
Mechanical & Fixed support & Bottom Si surface fixed \\
Mechanical & Free surfaces & Remaining external surfaces traction free \\
Mechanical & Interfaces & Internal material interfaces perfectly bonded \\
Mechanical & Symmetry & Symmetry condition applied at the central symmetry plane \\
\hline
\end{tabular}
\end{table}

\begin{figure}
 \centering
        \includegraphics[height=0.7\textwidth]{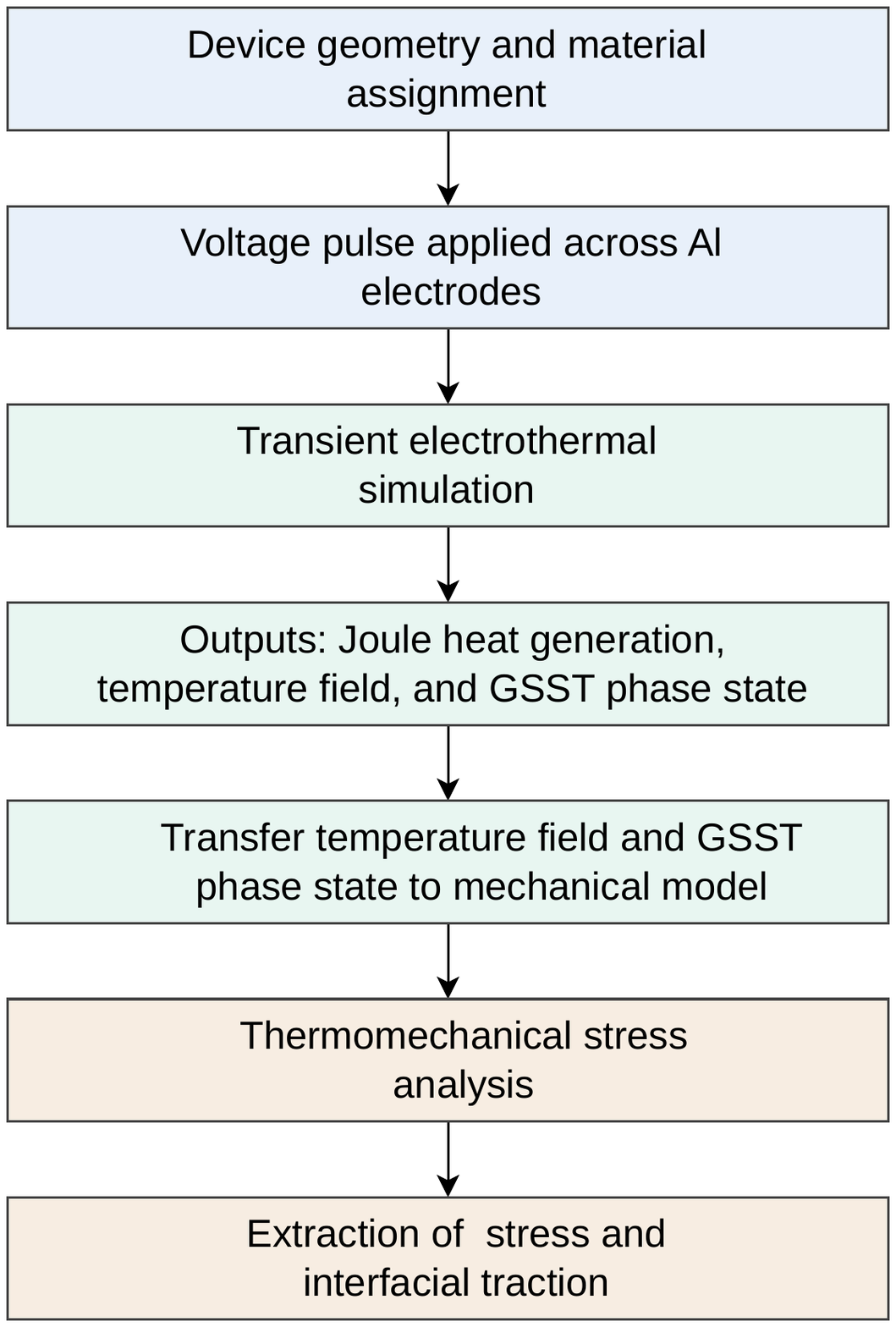}
 \caption{ Sequential simulation workflow used for the coupled electrothermal,and thermomechanical analysis. The voltage driven electrothermal simulation is first used to calculate Joule heat generation and the transient temperature field. The resulting temperature field and GSST phase state are then transferred to the mechanical model to evaluate stress evolution, and interfacial traction.}
\label{fig:flowchart}
\end{figure}

For the mechanical problem, the bottom surface of the Si substrate is fixed to prevent rigid body motion and to represent mechanical constraint from the underlying wafer. 
The remaining external surfaces are treated as traction free. 
All internal material interfaces are assumed to be perfectly bonded, so displacement continuity is enforced across adjacent domains. Because only half of the symmetric device structure is modeled, the symmetry boundary conditions are applied at the central symmetry plane. 
The overall simulation procedure is summarized in Figure.~\ref{fig:flowchart}.

\subsection{Electrothermal model}
\label{sec:electrothermal_model}
The transient temperature evolution of the device is obtained by coupling electrical conduction with heat transfer in solids. Because the programming pulse is applied as a voltage impulse between the electrodes, the local heat source is generated internally through Joule heating. Under the electroquasistatic assumption, the electrical problem is described by charge conservation and Ohm’s law,
\begin{equation}
\nabla \cdot \mathbf{J} = 0
\end{equation}

\begin{equation}
\mathbf{J} = \sigma_e \mathbf{E}
\end{equation}

\begin{equation}
\mathbf{E} = - \nabla V
\end{equation}
where J is the current density vector, $\sigma_e$ is the electrical conductivity, E is the electric field, and V is the electric potential. The volumetric heat generation term is then obtained from Joule dissipation as
\begin{equation}
Q_J = \mathbf{J} \cdot \mathbf{E} = \sigma_e |\lvert \nabla V \rvert|^2
\end{equation}

The temperature field is computed from the transient energy equation,
\begin{equation}
\rho C_p \frac{\partial T}{\partial t}
=
\nabla \cdot (k \nabla T) + Q_J
\end{equation}

\noindent{}where $\rho$, Cp, and k denote density, heat capacity, and thermal conductivity, respectively. Phase dependent properties are assigned to the GSST layer in order to capture the variation in thermal  response during switching. The thermal and electrical boundary conditions are summarized in Table~\ref{tab:boundary_conditions}. The voltage pulse is prescribed at the input electrode, while the opposite electrode is grounded. The programming sequence consists of 17 V, $30~\mu\mathrm{s}$ SET pulse that drives crystallization, followed after $30~\mu\mathrm{s}$ by a 25 V $20~\mu\mathrm{s}$ RESET pulse that melts and re-amorphizes the GSST, with rise and fall times of $2~\mu\mathrm{s}$ (Supplementary Material Figure S2).

\subsection{Phase change representation}
\label{sec:phase_change_model}

\subsubsection{Crystallization kinetics}

Crystallization of the GSST layer is modeled within the Kolmogorov–Johnson–Mehl–Avrami (KJMA) framework through a temperature-dependent evolution equation for the crystalline phase fraction of the solid-phase PCM. To account for non-isothermal switching conditions, the crystallization kinetics are represented using the modified KJMA rate equation \cite{farjas2006modification}, in which the crystallization rate depends explicitly on temperature. In the present COMSOL implementation, the phase evolution is solved numerically in parallel with the coupled electrical and thermal physics and is governed by

\begin{equation}
\frac{d\xi_{\text{cr}}}{dt} = n K(T) (1 - \xi_{\text{cr}}) \left[-\ln(1 - \xi_{\text{cr}})\right]^{(n-1)/n}
\end{equation}

\noindent where $\xi_{\text{cr}}$ represents the local crystalline phase fraction. Initially, the layer is fully amorphous with a value of $\xi_{\text{cr}} = 0$, and it reaches a value of $\xi_{\text{cr}} = 1$ upon complete transformation into the fully crystalline state. $K(T)$ is the temperature-dependent rate coefficient, and $n$ is the Avrami exponent. In this work, an Avrami exponent of $n = 3$ is adopted, corresponding to the bulk, three-dimensional growth mechanisms typically observed and reported for Ge--Sb--Te alloys~\cite{weidenhof2001laser,orava2012characterization}. 

The comprehensive temperature-dependent rate constant $K(T)$ is physically governed by steady-state nucleation and crystal-growth velocity. In this work, $K(T)$ is modeled based on the classical Turnbull--Fisher formulation for nucleation and the Wilson--Frenkel expression for crystal growth; these individual constituent models are fully detailed in Supplementary Section S3.

The present phase transition model assumes deterministic local crystallization kinetics and therefore does not explicitly account for the stochastic nature of nucleation and crystal growth or the resulting spatial evolution of the crystallization front. More sophisticated phase field or kinetic Monte Carlo approaches can capture these effects in greater detail\cite{bayle2020phase,miquel2024multi,ashwin2008fast,wang2021scheme}. However, since the primary objective of the present study is to evaluate the final thermomechanical loading associated with the fully crystallized and re-amorphized states, rather than the transient stress evolution during crystallization, the influence of spatially heterogeneous crystallization kinetics is expected to be limited and is therefore neglected.

\subsubsection{Melting and re-amorphization}

Melting and re-amorphization are modeled separately from crystallization using the phase change functionality in the heat transfer module. When the applied voltage pulse is sufficiently high and short in duration, the local temperature in the GSST layer rises above the melting range. In this regime, the phase transition is represented using an
enthalpy based apparent heat capacity formulation, in which latent heat is incorporated through an effective heat capacity distributed over a prescribed temperature interval around the melting temperature\cite{aryana2023toward}. The specific enthalpy can be expressed as
\begin{equation}
H(T) = \int_{T_0}^{T} C_p(T')\, dT' + L \theta_L(T)
\end{equation}

\noindent{}where $L = 147~\mathrm{kJ~kg^{-1}}$ \cite{aryana2023toward} is the latent heat of fusion and $\theta_L(T)$ is the liquid fraction modeled via a smoothed Heaviside step function. This function transitions continuously from $0$ to $1$ over a temperature interval of $\Delta T_m = 10~\mathrm{K}$ centered at the melting temperature $T_m = 890~\mathrm{K}$ (the explicit mathematical form of this step function is detailed in Section~S3 of the Supplementary Information). The corresponding apparent heat capacity is

\begin{equation}
C_{p,\mathrm{app}} = C_p + L \frac{d \theta_L}{dT}
\end{equation}
This formulation enables the melting process to be captured implicitly within the transient heat equation while preserving the latent heat contribution during the solid to liquid transition.

\subsection{Thermomechanical model}
\label{sec:thermomechanical_model}
The mechanical response of the multilayer device is described within the small strain linear elastic framework. The total strain tensor is decomposed into mechanical, thermal, and phase transformation contributions according to
\begin{equation}
\boldsymbol{\varepsilon}=
\boldsymbol{\varepsilon}_{\mathrm{mech}}+
\boldsymbol{\varepsilon}_{\mathrm{th}}+
\boldsymbol{\varepsilon}_{\mathrm{tr}}
\end{equation}

The thermal strain is written as
\begin{equation}
\boldsymbol{\varepsilon}_{\mathrm{th}}=\alpha (T - T_0)\,\mathbf{I}
\end{equation}

\noindent{}where $\alpha$ is the coefficient of thermal expansion, T0 is the reference temperature, and I is the identity tensor. The constitutive relation is then expressed as

\begin{equation}
\boldsymbol{\sigma}
=\mathbf{C} :\left(\boldsymbol{\varepsilon}-
\boldsymbol{\varepsilon}_{\mathrm{th}}-\boldsymbol{\varepsilon}_{\mathrm{tr}}\right)
\end{equation}

\noindent{}where $\sigma$ is the Cauchy stress tensor and C is the elastic stiffness tensor. For isotropic materials, C is determined from Young’s modulus and Poisson’s ratio.

To account for the volume change associated with phase transformation, an additional transformation strain is introduced in the GSST layer. In an isotropic approximation, this contribution may be written as
\begin{equation}
\boldsymbol{\varepsilon}_{\mathrm{tr}}=\beta \xi_c \,\mathbf{I}
\end{equation}

\noindent{}where $\beta$ is an effective phase transformation strain coefficient and $\xi_c$ represents the instantaneous local crystalline phase fraction. This term enables the model to capture stress development associated not only with thermal expansion mismatch, but also with density driven contraction or expansion during switching. The coefficient $\beta$ ($= -0.016$) is negative, reflecting densification upon crystallization; based on the densities in Table~\ref{tab:gsst_properties}, full crystallization induces a volumetric shrinkage of $4.9\%$, corresponding to an isotropic linear strain of $-1.6\%$. Phase-dependent thermomechanical properties $P$ of the GSST layer are interpolated linearly as $P = \xi_c P_c + (1 - \xi_c) P_a$, where the subscripts $c$ and $a$ denote the crystalline and amorphous states, respectively. Because $\boldsymbol{\varepsilon}_{\mathrm{tr}}$ returns to zero as $\xi_c \to 0$ upon melting, the molten phase is approximated with the density and elastic properties of the amorphous phase.

The interface traction vector at the PCM--heater interface was calculated from the Cauchy stress tensor as
\begin{equation}
\mathbf{t} = \boldsymbol{\sigma}\mathbf{n},
\end{equation}
where $\mathbf{n}$ is the unit normal vector to the interface. The normal traction was evaluated as
\begin{equation}
t_n = \mathbf{t}\cdot\mathbf{n},
\end{equation}
and the shear traction was evaluated from the tangential component of the traction vector as
\begin{equation}
t_s = \mathbf{t} - (\mathbf{t}\cdot\mathbf{n})\mathbf{n}
\end{equation}

The normal traction quantifies the opening-mode component of the interfacial loading, whereas the shear traction represents the total sliding-mode traction along the interface. Positive $t_n$ denotes tensile (opening) traction, and the shear traction is reported as the magnitude $|\mathbf{t}_s|$ (see Supplementary Section~S5 for internal-boundary extraction details).

During the RESET pulse, the PCM locally exceeds its melting temperature ($T_m = 884~\mathrm{K}$). Although a single-branch deviatoric Generalized Maxwell viscoelastic term (branch shear modulus of $1~\mathrm{MPa}$ and relaxation time $\tau_v = 1~\mu\mathrm{s}$) was included in the GSST domain, this relaxing contribution is negligible compared to the elastic shear modulus of the amorphous phase ($\sim 8.2~\mathrm{GPa}$, evaluated from $E_a = 21~\mathrm{GPa}$ and $\nu = 0.27$); consequently, the molten phase effectively retains the continuum stiffness of the amorphous state ($\xi_c \to 0$).

\subsection{Material properties}
Phase dependent thermophysical and mechanical properties are assigned to the GSST layer, while fixed properties are used for the substrate, insulation, heater, electrodes, and cladding materials. For GSST, separate values are specified for the amorphous and crystalline states in order to account for changes in density, heat capacity, thermal conductivity, electrical conductivity, elastic modulus, and coefficient of thermal expansion following phase transformation. Since the electrothermal and mechanical responses are highly sensitive to these parameters, the phase-dependent GSST properties used in the simulation are summarized in Table~\ref{tab:gsst_properties}, while the fixed properties of the substrate, insulation, heater, electrode, and cladding materials are summarized in Table~\ref{tab:other_material_properties}.

Experimentally reported mechanical properties for GSST are limited. Therefore, the Young’s modulus, Poisson’s ratio, and coefficient of thermal expansion were approximated using values reported for GST. This assumption is reasonable for the present study because both materials are Ge–Sb–Te-based chalcogenide PCMs and the main objective is to compare geometry-dependent traction trends under identical material assumptions. Since the same mechanical properties are used for all geometries, the comparative assessment of interfacial loading is expected to remain meaningful. However, this approximation may affect the absolute traction magnitudes, and future measurements of GSST mechanical properties would further refine the model.

\begin{table}[ht]
\caption{\label{tab:gsst_properties}Properties of GSST used in the simulation.}
\begin{tabular*}{\textwidth}{@{}l@{\extracolsep{\fill}}cc@{}}
\hline
Property & PCM (Amorphous)--GSST & PCM (Crystalline)--GSST \\
\hline
Density (kg m$^{-3}$) & 5270 & 5530 \\
Heat capacity (J kg$^{-1}$ K$^{-1}$) & 285 & 325 \\
Electrical conductivity (S m$^{-1}$) & 0.3 & 300 \\
Thermal conductivity (W m$^{-1}$ K$^{-1}$) & 0.2 & 0.48 \\
Coefficient of thermal expansion ($10^{-6}$ K$^{-1}$) & 13.6 & 17.4 \\
Young's modulus (GPa) & 21 & 27 \\
Poisson's ratio & 0.27 & 0.27 \\
\hline
\textit{Phase-change parameters} & & \\

Transformation strain coefficient, $\beta$ (--) & \multicolumn{2}{c}{$-0.016$} \\
Melting temperature, $T_m / \Delta T_m$ (K) & \multicolumn{2}{c}{890 / 10} \\
Latent heat of fusion, $L$ (kJ kg$^{-1}$) & \multicolumn{2}{c}{147} \\
\hline
\end{tabular*}
\vspace{2pt}

\end{table}

\begin{table}
\centering
\caption{Material properties used in the simulation.}
\label{tab:other_material_properties}
\begin{tabular}{lcccccc}
\hline
Material & Density & Heat Capacity & Thermal Conductivity & CTE & Young's Modulus & Poisson's Ratio \\
         & (kg/m$^3$) & (J/kg K) & (W/m K) & ($10^{-6}$/K) & (GPa) & \\
\hline
Silicon        & 2329 & 700 & 131  & 2.6 & 170 & 0.28 \\
Doped Silicon  & 2328 & 700 & 100  & 2.6  & 170 & 0.30 \\
SiO$_2$        & 2648 & 740 & 1.35 & 0.5 & 70  & 0.17 \\
SiN$_x$        & 2200 & 700 & 0.7  & 2   & 200 & 0.22 \\
Aluminum       & 2700 & 900 & 237  & 24  & 69  & 0.33 \\
\hline
\end{tabular}
\label{tab:material}

\end{table}

\noindent The material properties used in the simulation. Density, specfic heat capacity, and thermal and electrical conductivity were taken from Refs\cite{aryana2025thermal,zhang_broadband_pcm}, while mechanical properties were taken from Refs\cite{park2008thermomechanical,cywar2020void}.

\subsection{Finite element implementation and mesh}
\label{sec:fem_mesh}

The coupled simulations were performed using the finite element method in COMSOL Multiphysics. The computational domain was discretized using a swept three dimensional finite element mesh through the multilayer stack. 
A structured rectangular surface mesh was used in the GSST region and swept through the thickness of the PCM layer, while the surrounding material regions were meshed using an unstructured triangular surface mesh and swept along the thickness direction. 
At least four mesh elements were used across the thickness of each thin layer to resolve through thickness temperature gradients and the associated stress variation.

Local mesh refinement was applied in the active device region, particularly near the GSST layer, doped-Si heater, and SiN$_x$, where large thermal gradients and stress concentrations are expected. A coarser mesh was used in the Si substrate and buried oxide regions away from the active region to reduce computational cost. 
The same meshing strategy was used for all PCM geometries to ensure a consistent comparison among the patch, grating, pillar array, and perforated fishnet film configurations.A mesh-refinement study was performed to ensure that the representative edge-averaged traction values used for comparing the different geometries were insensitive to further mesh refinement. Although the raw maximum traction at sharp geometric discontinuities remains affected by local corner singularities, the averaged traction metrics used in this study showed stable trends under mesh refinement with changes of 0.03–3.8\% between the two finest meshes (Supplementary Section S5 and Table S2)

\section{Results and Discussion}

\subsection{Electrothermal and phase-transition response}

Before evaluating the thermomechanical response, the electrothermal and phase-transition behavior of the four PCM geometries was examined under the same electrical excitation. The average temperature evolution and phase-fraction histories are detailed in the Supplementary Information (Supplementary Section~S4 and Figures~S4--S7). The results show that the four configurations experience comparable switching conditions, with nearly identical average temperature evolution and phase-transition behavior during the SET and RESET pulses; because the average temperature profiles overlap closely across all four structures, a single representative curve is plotted in Figure~S5. During the SET pulse, the average GSST temperature exceeds the crystallization activation range at $\approx 8~\mu\mathrm{s}$ and remains well below the melting range (peak $\approx 660~\mathrm{K}$), so that crystallization is completed at $\approx 11~\mu\mathrm{s}$. During the RESET pulse, the GSST begins to melt at $\approx 69~\mu\mathrm{s}$, is fully molten at $\approx 74~\mu\mathrm{s}$, and is quenched into the amorphous state after the pulse is removed at $80~\mu\mathrm{s}$. The comparable electrothermal and phase-transition responses establish a common thermal basis for the subsequent mechanical comparison, thereby minimizing variation in thermal loading as a confounding factor.

\subsection{Interface Traction in PCM Geometries}
\label{sec:interface_trac}
Although the average temperature evolution remains similar among the different PCM geometries, localized mechanical loading at material interfaces can vary significantly because of differences in structural confinement and geometric discontinuities. Since experimental studies have identified interface degradation and delamination as dominant reliability failure pathways in electrothermally switched PCM devices\cite{popescu2025failure}, a local interfacial metric is required to assess  the geometry dependent mechanical response. For this reason, interface traction was used as the primary reliability metric in this study. Interface traction directly quantifies the mechanical load transmitted across the PCM–heater interface. The normal traction component represents opening-mode loading associated with interfacial separation, whereas the shear traction component represents sliding-mode loading along the interface. These traction components are directly related to interfacial fracture and delamination mechanisms commonly described in cohesive zone and mixed-mode fracture frameworks\cite{xu1994numerical,sorensen2014mixed,camanho2003numerical}. Therefore, interface traction provides a mechanically relevant metric for evaluating localized interfacial failure susceptibility in PCM photonic platforms.

A critical challenge in evaluating this interfacial reliability is the presence of stress singularities at geometric discontinuities, specifically the corners of the PCM--heater interface. Numerical results indicate that the raw maximum traction at these corners is mesh-dependent. Accordingly, the primary comparison was based on the normal traction over a representative portion of each interface path extending toward the edge but ending before the singularity-sensitive terminal region. For the patch, grating, and fishnet structures, this region extends from the symmetry line to the onset of the sharp traction increase near the peripheral edge, whereas for the pillar geometry an analogous central portion of a representative pillar edge was selected to exclude the localized concentrations at both pillar edge corners. The terminal edge corner regions remain visible in the traction profiles to illustrate local traction increment but were not used as the primary comparison metric. The geometry-specific averaging intervals and corresponding mesh convergence results are provided in the Supplementary Information (Supplementary Section~S5 and Table~S2). This approach allows a consistent comparison of the four geometries based on their representative interface loading. All tractions are evaluated at $t = 60~\mu\mathrm{s}$, i.e., at the end of post-SET cooling, when the GSST is fully crystalline and both the interfacial traction and the volume-averaged hydrostatic tension reach their maximum values (Supplementary Figure S9).

\begin{figure}
 \centering
        \includegraphics[height=0.7\textwidth]{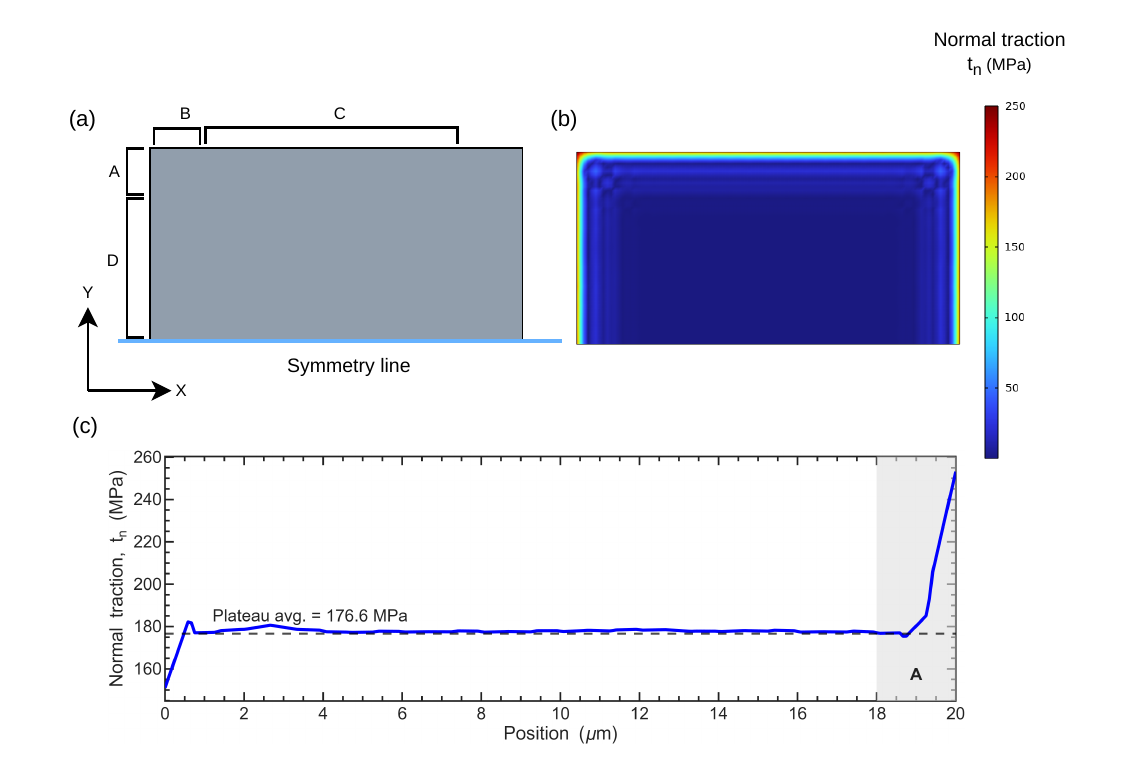}
 \caption{ Analysis of the Patch structure. (a) Schematic of the half-model geometry; labels A–D define boundary zones and the blue line denotes the device symmetry line. (b) 2D spatial distribution of normal traction at the PCM–heater interface at the maximum stress state at 60 \(\mu \)s. (c) Normal traction profile  extracted along path D from the symmetry line (position = 0) to the structure edge (position = 20 \(\mu \)m). The profile maintains a 176.6 MPa plateau until 18 \(\mu \)m, followed by a sharp traction spike at the peripheral edge (A, the shaded region).}
\label{fig:Traction_patch}
\end{figure}

The normal traction distribution for the patch structure is shown in Figure \ref{fig:Traction_patch}. Along path D, the traction remains nearly uniform from the symmetry line to the onset of the sharp increase near the peripheral edge, with an average value of 176.6 MPa over the representative interface region. Beyond this region, the traction rises sharply as the peripheral PCM–heater corner is approached, reflecting the local stress concentration at the geometric discontinuity. The patch structure is used as the continuous film reference for comparison with the patterned geometries

\begin{figure}
 \centering
        \includegraphics[height=0.65\textwidth]{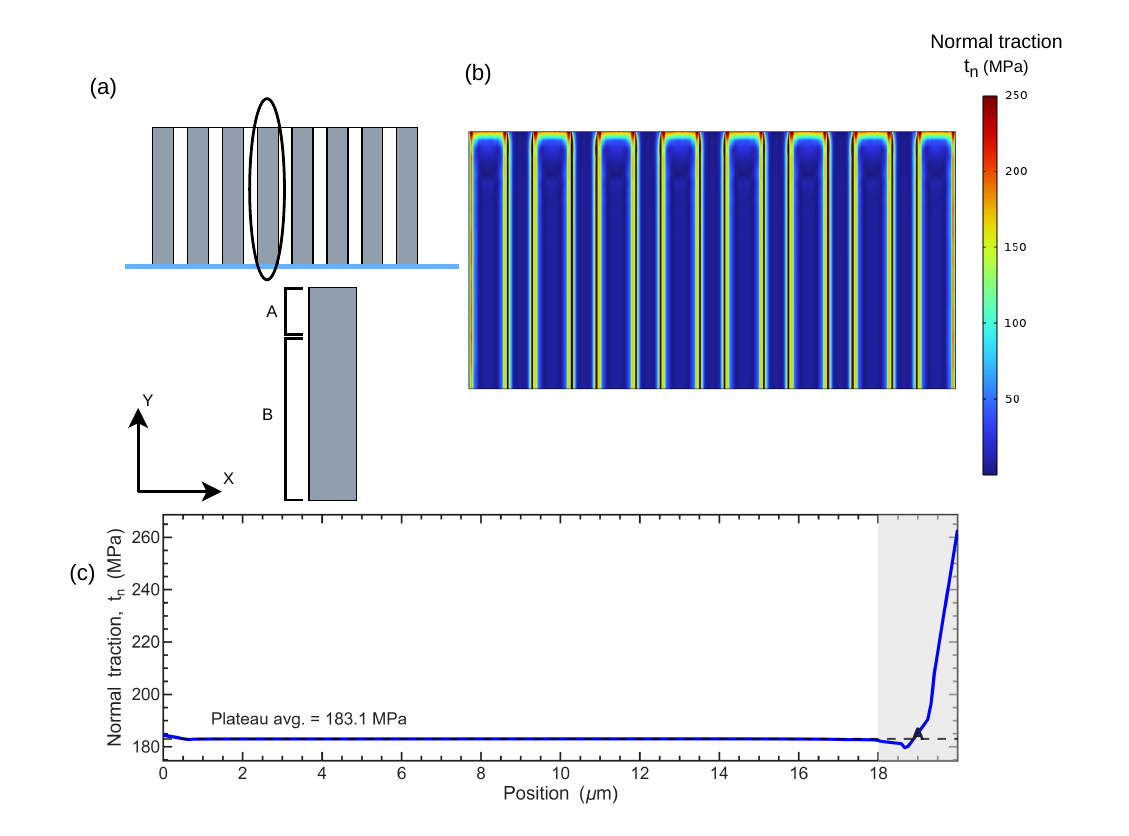}
 \caption{Analysis of the grating structure. (a) Schematic of the half-model geometry; labels A–B define boundary zones and the blue line denotes the device symmetry line. (b) 2D spatial distribution of normal traction at the PCM–heater interface at the maximum stress state at 60 \(\mu \)s . (c) Normal traction profile extracted along path B (along a grating line) from the symmetry line (position = 0) to the structure edge (position = 20 \(\mu \)m). The profile maintains a 183.1 MPa plateau until 18 \(\mu \)m, followed by a sharp traction spike at the peripheral edge (A, the shaded region).}
\label{fig:Traction_grating}
\end{figure}

The grating and pillar structures are shown in Figures \ref{fig:Traction_grating} and \ref{fig:Traction_pillar}, respectively. For the grating structure, the normal traction remains nearly uniform over the representative interface region, with an average value of 183.1 MPa, before increasing near the peripheral edge. The two-dimensional distribution also shows localized traction concentrations along the edges of the individual grating lines. For the pillar structure, the traction is lowest over the central portion of a representative pillar and increases toward both pillar edges, giving an average value of 175.6 MPa over the selected central region. Both values are comparable to the patch value of 176.6 MPa.

\begin{figure}
 \centering
        \includegraphics[height=0.65\textwidth]{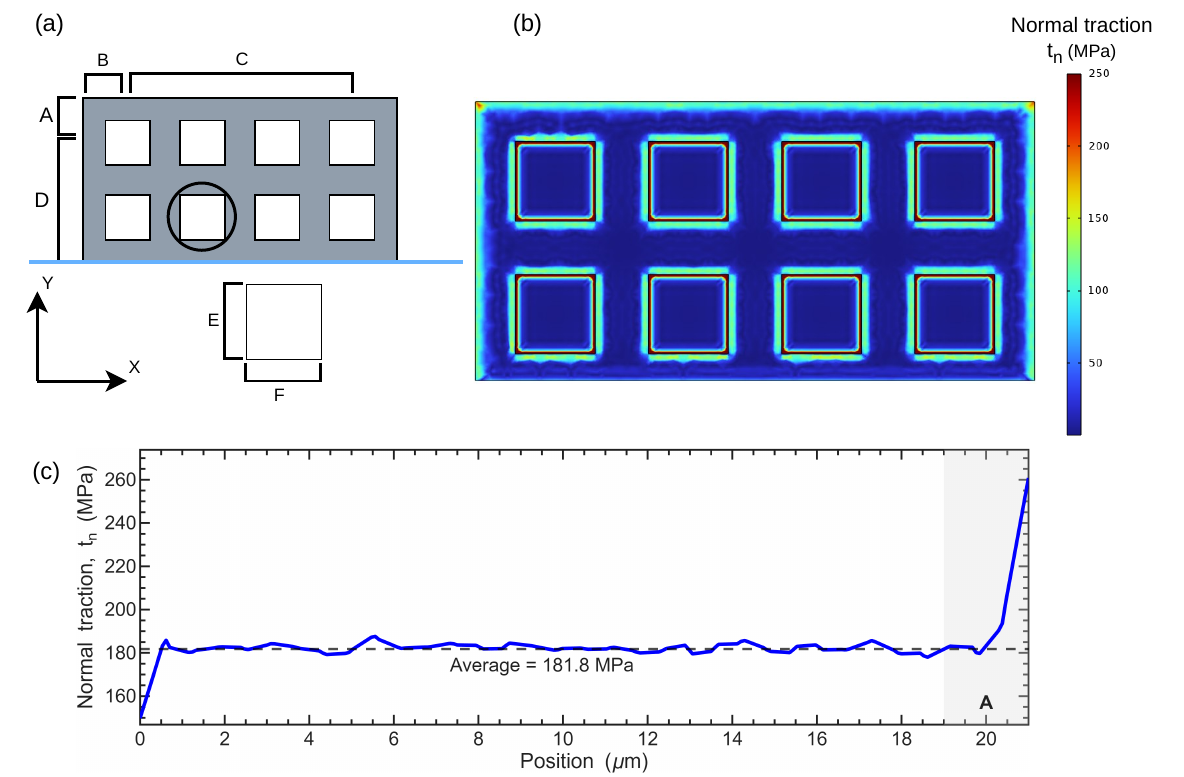}
 \caption{Analysis of the Fishnet structure. (a) Schematic of the half-model highlighting the interconnected mesh and hole dimensions (A–F). (b) 2D traction heatmap at the PCM–heater interface illustrating stress distribution around perforated regions. (c) 1D traction profile extracted along the interface path from the symmetry line (position = 0) to the structure edge (position = 21 \(\mu \)m). The design achieves an average traction plateau of 181.8 MPa(0–19~$\mu\text{m}$), with the highest stress concentration localized at the peripheral edge (A, the shaded region).}
\label{fig:Traction_fishnet}
\end{figure}

\begin{figure}
 \centering
        \includegraphics[height=0.6\textwidth]{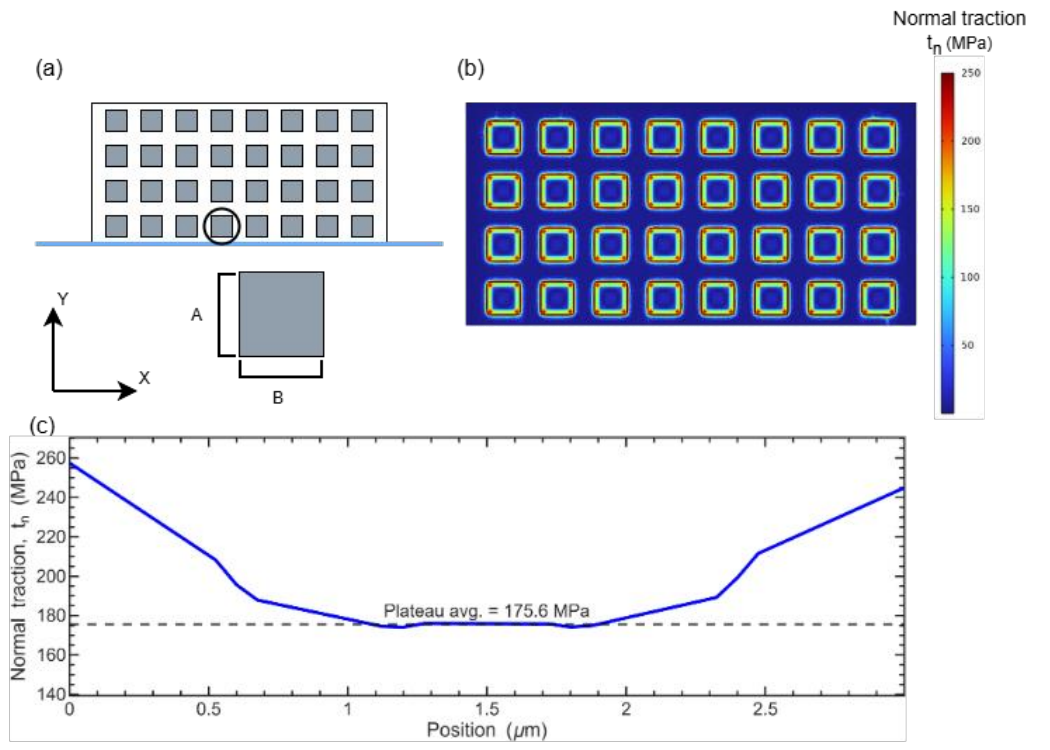}
 \caption{Analysis of the pillar structure. (a) Schematic of the half-model showing the isolated pillar array and a magnified view of the selected pillar; edge A indicates the traction-extraction path. (b) Two-dimensional distribution of normal traction at the PCM–heater interface, showing elevated traction near the perimeters and corners of the individual pillars. (c) Normal traction profile extracted along the 3 \(\mu \)m long edge A of the selected pillar, from one corner to the other. The representative average over the central 1–2 \(\mu \)m segment of the edge is 175.6 MPa, while the traction increases toward both pillar corners.}
\label{fig:Traction_pillar}
\end{figure}

The fishnet geometry presented in Figure \ref{fig:Traction_fishnet} retains a continuous PCM network while introducing periodic openings. The traction profile shows small fluctuations over the representative interface region, with an average value of 181.8 MPa, followed by a sharp increase near the peripheral edge. The two-dimensional distribution also shows localized traction concentrations around the boundaries of the internal openings. However, the representative average remains comparable to those of the patch, grating, and pillar structures. The internal openings therefore modify the local traction distribution without producing a marked change in the representative normal traction.

The shear traction response provides complementary information on sliding-mode loading at the PCM--heater interface. The representative shear traction values are $39.0~\mathrm{MPa}$ for the patch, $36.8~\mathrm{MPa}$ for the grating, $44.5~\mathrm{MPa}$ for the fishnet, and $44.3~\mathrm{MPa}$ for the pillar structure. The shear traction varies somewhat more among the geometries (about $19\%$) than the normal traction, but the variation is not monotonic with segmentation: the segmented grating shows the lowest value, whereas the fishnet and pillar structures, which contain the largest density of internal edges, show the highest values. The results therefore do not indicate a consistent redistribution of the interfacial loading from the normal to the shear component. The representative values are summarized in Table~\ref{tab:tractions}.

\begin{table}[ht]
\caption{\label{tab:tractions}Summary of representative interface tractions ($t_n$ and $|\mathbf{t}_s|$) evaluated over the same averaging intervals at the PCM--heater interface ($t = 60~\mu\mathrm{s}$).}
\begin{tabular*}{\textwidth}{@{}l@{\extracolsep{\fill}}ccc@{}}
\hline
Geometry & Averaging interval & $t_n$ (MPa) & $|\mathbf{t}_s|$ (MPa) \\
\hline
Patch & 0--18 $\mu$m (path D) & 176.6 & 39.0 \\
Grating & 0--18 $\mu$m (path B) & 183.1 & 36.8 \\
Fishnet & 0--19 $\mu$m & 181.9 & 44.5 \\
Pillar & 1--2 $\mu$m (edge A, center) & 175.6 & 44.3 \\
\hline
\end{tabular*}
\end{table}

Collectively, the representative normal traction ranges from $175.6$ to $183.1~\mathrm{MPa}$ (an absolute spread of $7.5~\mathrm{MPa}$, or about $4\%$), while the representative shear traction ranges from $36.8$ to $44.5~\mathrm{MPa}$ (an absolute spread of $7.7~\mathrm{MPa}$, or about $19\%$). Thus, despite the larger relative percentage variation arising from its lower baseline magnitude, the absolute variation in shear traction across the four geometries is nearly identical to that of the normal traction. Furthermore, the spread of the normal traction is comparable to the residual discretization uncertainty of the traction metric: between the two finest meshes, the averaged normal traction changes by up to $3.8\%$ (fishnet) (Supplementary Section~S5). Within this uncertainty, the four geometries experience comparable opening-mode loading, and neither traction component shows a systematic dependence on geometric segmentation. The improved endurance of patterned structures reported experimentally may consequently reflect differences in their resistance to delamination rather than a reduction in the applied interface traction. In segmented layouts, the direct cladding--heater contacts formed between neighboring PCM features have been proposed to provide anchoring regions that interrupt the continuous delamination path~\cite{popescu2025failure}. Because the $\mathrm{SiN}_x$--Si interface is expected to be more strongly adherent than the GSST--Si interface, these contacts can arrest or deflect an interfacial crack. Such anchoring may allow patterned structures to sustain similar traction levels while limiting the spatial extent of debonding. A complementary crack-propagation analysis could provide further insight into how cracks interact with these anchoring regions and how segmentation influences the path and extent of interfacial delamination.

\subsection{Effect of Fabrication Induced Residual Stress in PCM}
\label{sec:Fabrication_stress}
In addition to the stresses generated during thermal loading and phase transformation, the PCM may contain intrinsic stress introduced during fabrication, arising from deposition and processing conditions. To investigate this effect, a uniform triaxial intrinsic stress state was introduced in the PCM prior to thermal loading for the patch geometry. Three cases were considered: no intrinsic stress, compressive intrinsic stress, and tensile intrinsic stress. The tensile and compressive cases correspond to an equivalent stress level of $\pm 200$ MPa in the PCM. To assess the influence of fabrication-induced stress on the mechanically relevant interface considered in this study, the normal traction along the PCM--heater interface was evaluated.

\begin{figure}
 \centering
        \includegraphics[width=0.8\textwidth]{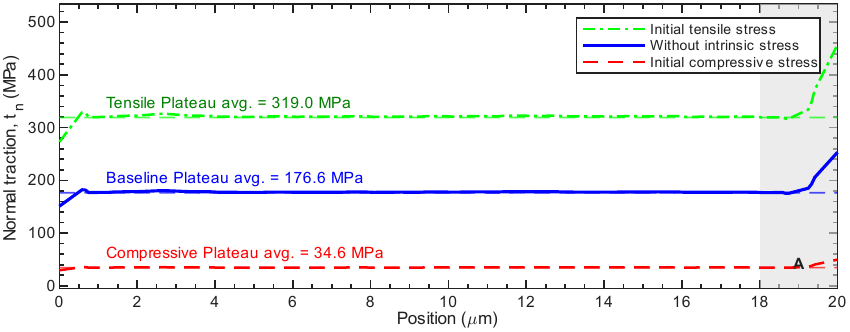}
 \caption{Effect of fabrication-induced intrinsic stress in the PCM on normal traction along the PCM–heater edge interface (patch geometry, $t = 60~\mu\text{s}$).}
\label{fig:Intrnsic-compressive}
\end{figure}

Figure \ref{fig:Intrnsic-compressive} compares the normal traction profiles for the three intrinsic-stress conditions. The baseline case without intrinsic stress exhibits a plateau average of 176.6 MPa. Introducing compressive intrinsic stress substantially reduces the plateau traction to 34.6 MPa, whereas tensile intrinsic stress increases the plateau traction to 319.0 MPa. This large shift in the plateau response indicates that intrinsic stress in the PCM acts as an initial mechanical bias superimposed on the thermomechanically generated traction during phase switching. Compressive intrinsic stress partially counteracts the tensile opening-mode loading at the PCM--heater interface, while tensile intrinsic stress reinforces it and substantially increases the interfacial loading level.

The same relative increase and decrease observed in the plateau region is also maintained near the corner: compressive intrinsic stress reduces the traction level, whereas tensile intrinsic stress increases it. However, because the near corner response is strongly affected by local stress concentration, the plateau-averaged traction is used as the main quantitative metric for comparing the influence of intrinsic stress. These results demonstrate that fabrication-induced intrinsic stress in the PCM can strongly alter the interfacial mechanical response. Therefore, the residual stress state of the PCM should be considered as a key fabrication-dependent parameter that can either mitigate or amplify delamination susceptibility in PCM photonic structures.

\subsection{Effect of pre-stressing in the cladding layer}
\label{sec:cladding_prestress}
Stress engineering of surrounding thin-film layers provides an intentional route for modifying the mechanical state of multilayer devices. In deposited thin films and coatings, residual stress is strongly influenced by growth conditions, microstructure, and processing parameters, and therefore can be treated not only as an unwanted fabrication artifact but also as a controllable design variable \cite{abadias2018stress}. Stressed dielectric capping layers, including SiN-based stressors, have also been used to transfer strain into active device regions in semiconductor systems \cite{jaikissoon2024cmos}. Motivated by this concept, the influence of pre-stress in the SiN$_x$ cladding layer was examined in the present PCM photonic structure.

To investigate this effect, three cases were considered: (i) no pre-stress, (ii) tensile pre-stress, and (iii) compressive pre-stress applied to the SiN$_x$ cladding prior to thermal loading. The imposed initial strain corresponds to a uniform triaxial cladding stress state with an equivalent stress magnitude of approximately $\pm 300$ MPa, within the range of residual stresses commonly obtained in deposited $SiN_x$ films\cite{abadias2018stress}. The normal traction along the PCM--heater interface was evaluated because this metric is directly related to opening-mode interfacial separation and delamination mechanisms at the PCM--heater interface.

\begin{figure}
 \centering
        \includegraphics[width=0.8\textwidth]{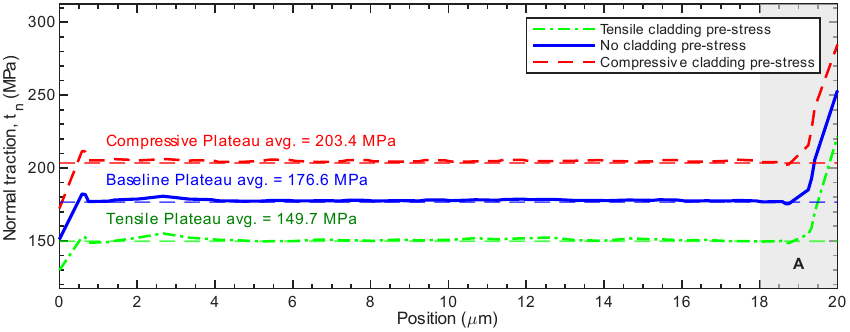}
 \caption{Effect of cladding prestress on normal traction along the PCM–heater edge interface. (patch geometry, $t = 60~\mu\text{s}$)}
\label{fig:cladding}
\end{figure}

To evaluate the effect of cladding pre-stress on the mechanically relevant interface, the normal traction was extracted along the same representative PCM--heater edge path used for the patch structure in Section ~\ref{sec:interface_trac}. This allows the pre-stressed cases to be compared directly with the baseline traction response. Figure \ref{fig:cladding} compares the normal-traction profiles for the three cladding pre-stress conditions. The baseline case without cladding pre-stress gives a representative average traction of 176.6 MPa. Compressive cladding pre-stress increases this value to 203.4 MPa, whereas tensile cladding pre-stress reduces it to 149.7 MPa. Relative to the baseline case, these changes correspond to an increase and decrease of approximately 15\%, respectively.

This comparison shows that intentional pre-stressing of the cladding layer can modify the opening-mode loading transmitted to the PCM--heater interface, although the effect is moderate for the stress level considered here. Compressive cladding pre-stress increases the interfacial traction relative to the baseline, whereas tensile cladding pre-stress reduces it. The opposite trend indicates that the cladding stress state can influence the mechanical constraint acting on the PCM, but its effect is indirect because the pre-stress is introduced in the surrounding encapsulation layer rather than in the PCM itself. Therefore, cladding pre-stress may be considered as a secondary stress-engineering parameter for tuning interfacial loading in PCM photonic structures.

\section{Conclusion}

A thermomechanical modeling framework was developed to evaluate interfacial loading in electrothermally switched PCM photonic structures. The model couples Joule heating, transient heat transport, phase transition induced volumetric strain, thermal expansion mismatch, and mechanical constraint in a multilayer GSST device stack. Because experimentally observed failures in optical PCM devices are often associated with interface delamination, the analysis focused on mode resolved PCM–heater interface traction rather than relying solely on bulk stress metrics.

The representative normal and shear tractions were comparable among the patch, grating, fishnet, and pillar structures within the numerical uncertainty of the analysis and showed no systematic dependence on geometric segmentation. The traction results therefore do not provide a clear basis for ranking delamination susceptibility according to the magnitude of interfacial loading alone. The improved endurance of patterned structures reported experimentally may instead reflect differences in their resistance to delamination. In segmented layouts, direct cladding–heater contacts formed between neighboring PCM features can act as anchoring regions that interrupt the continuous delamination path. Such anchoring may allow patterned structures to experience similar interface traction while limiting the spatial extent of debonding. A complementary crack-propagation analysis could provide further insight into how cracks interact with anchoring regions and how segmentation influences the path and extent of interfacial delamination.

In contrast to the relatively small variation among the geometries, fabrication-induced stress strongly altered the interfacial response. Compressive residual stress in the PCM opposed the thermomechanically generated opening traction, whereas tensile residual stress reinforced it. Pre-stress in the cladding produced a more moderate response, with tensile and compressive cladding stress acting in the opposite direction to the corresponding PCM stress states. Residual-stress control in the PCM and stress engineering of the cladding can therefore provide complementary approaches for managing interfacial loading.

Several simplifications should be noted. The mechanical properties of GSST were approximated by those of GST, interfaces were assumed to be perfectly bonded, and a single switching cycle with simplified, deterministic crystallization kinetics was simulated. The present results therefore compare the interfacial loading among geometries rather than predict absolute delamination thresholds or cycle lifetimes. Measured GSST elastic and thermal-expansion properties, cohesive-zone or fracture-mechanics models of the PCM heater interface, and multi-cycle simulations are natural extensions of this work.

%
%

\ack{ [PI to complete: persons/institutions acknowledged]}

\funding{[PI to complete: funding agencies and grant numbers]}

\roles{T.G.B.: Conceptualization, Methodology, Software, Formal analysis, Investigation, Visualization, Writing- original draft. M.H.: Methodology, Validation, Writing- review \& editing. J.H.: Conceptualization, Supervision, Writing- review \& editing. H.J.K.: Conceptualization, Supervision, Project administration, Funding acquisition, Writing- review \& editing.}


\data{The data that support the findings of this study are available from the corresponding author upon reasonable request.}

\suppdata{Supplementary Information is available online (device dimensions, pulse sequence, phase change modeling, electrothermal and phase-change response, mesh-convergence study and hydrostatic stress evolution).}

\bibliographystyle{iopart-num-title}
\bibliography{references}

\end{document}